\documentclass[a4paper,11pt]{article}
\pdfoutput=1
\usepackage{jheppub}
\makeatletter
\gdef\@fpheader{\mbox{}}   
\makeatother
\hypersetup{pdfproducer={pdfTeX}}
\usepackage[T1]{fontenc}
\usepackage{lmodern}

\newcommand{\Bsix}{\ensuremath{\mathcal{B}_{6\ell}}}
\newcommand{\mphi}{\ensuremath{m_\phi}}
\newcommand{\abinv}{\ensuremath{\mathrm{ab}^{-1}}}
\newcommand{\fbinv}{\ensuremath{\mathrm{fb}^{-1}}}
\newcommand{\Zthree}{\ensuremath{\mathbb{Z}_3}}

\title{\boldmath Lepton flavor violation by three units in Higgs boson decays to six leptons}

\author{Renjie Wang}
\affiliation{Institute of High Energy Physics, Chinese Academy of Sciences,\\Beijing 100049, China}
\emailAdd{rjwang@ihep.ac.cn}

\abstract{If new interactions break electron and muon number only down to a residual \Zthree, they cannot induce any transition with $\Delta L_e=-\Delta L_\mu=\pm1$ or $\pm2$, and the smallest flavor change in the electron-muon sector is three units. The lepton-number-conserving transition $(\Delta L_e,\Delta L_\mu)=(3,-3)$ has no probe in neutrinoless decays of a single charged lepton. It can, however, appear in Higgs boson decays $h\to\phi\phi\phi\to3e^-3\mu^+$ through a light complex scalar $\phi$ that carries two units of $L_e-L_\mu$. The final state is fully visible: three electrons of one charge, three muons of the opposite charge and three $e\mu$ resonances of equal mass. Reinterpreting three LHC Run-2 multilepton searches, we obtain observed upper limits of $(0.2$--$1.2)\times10^{-5}$ on the branching ratio for $m_\phi=8$--40~GeV from the five-lepton region of an ATLAS search with $140\,\fbinv$. We then design a dedicated search for the HL-LHC with a six-lepton signal region, which reconstructs three equal-mass resonances, and a five-lepton signal region, which retains the events in which one soft lepton is lost. For a detector simulation at an average pileup of 200 with Run-2 lepton and trigger performance, the background remains below one event per mass window and the projected median upper limit is $(0.7$--$1.0)\times10^{-7}$, corresponding to $\Lambda/|c_3|$ up to 570~TeV for the operator $(H^\dagger H)\phi^3/\Lambda$. We quantify how this reach depends on the soft-lepton efficiencies, the trigger thresholds and the background model.}

\keywords{Lepton Flavour Violation (charged), Higgs Properties, New Light Particles, Specific BSM Phenomenology}

\begin{document}
\maketitle
\flushbottom

\section{Introduction}
\label{sec:intro}

Charged-lepton flavor violation (CLFV) has been searched for almost exclusively in transitions that change electron and muon number by one unit, such as $\mu\to e\gamma$, $\mu\to3e$ and $\mu\to e$ conversion, or by two units, such as muonium-antimuonium conversion~\cite{Heeck:2024uiz}. Which of these transitions new physics can induce is decided by the flavor symmetry that survives in the lepton sector~\cite{Calibbi:2025fzi}. If new interactions break electron and muon number only down to a discrete \Zthree, they cannot induce any transition with $\Delta L_e=-\Delta L_\mu=\pm1$ or $\pm2$, and the smallest nonzero flavor change in the electron-muon sector is three units. Heeck, Sokhashvili and Thapa classified the corresponding operators~\cite{Heeck:2025jfs}. At mass dimension seven they also change total lepton number and are probed through Michel parameters, while neutrinoless three-unit CLFV first appears at dimension ten. Both dimension-ten classes conserve total lepton number, and only the class $(\Delta L_e,\Delta L_\mu,\Delta L_\tau)=(3,-2,-1)$ leads to neutrinoless lepton decays, $\tau\to eee\bar\mu\bar\mu$ or $\tau\to\mu\mu\mu\bar e\bar e$. The class $(3,-3,0)$ has no such probe. Large rates for three-unit CLFV require light new particles, which then appear at colliders~\cite{Heeck:2025jfs}.

The Higgs boson is a natural source of such particles. Consider a complex scalar $\phi$ that carries two units of $L_e-L_\mu$. Since $\phi$ and $\phi^2$ carry nonzero \Zthree\ charge, the leading single-Higgs vertex that changes $L_e-L_\mu$ in the effective theory we retain is $h\phi^3$. The decay $h\to\phi\phi\phi$ followed by $\phi\to e^-\mu^+$ then produces six visible leptons with $(\Delta L_e,\Delta L_\mu)=(3,-3)$: three electrons of one charge, three muons of the opposite charge, and three $e\mu$ pairs that each reconstruct $\mphi$ and whose summed four-momenta reconstruct $m_h$. Some ingredients of this signature have been studied separately. A residual \Zthree\ in the charged-lepton sector has been considered for a light flavon, constrained through the $\tau$ decays that the symmetry allows~\cite{Muramatsu:2016bda}. Multiscalar Higgs decays have been studied with flavor-conserving scalars~\cite{Curtin:2013fra,Helmboldt:2016zns,Izaguirre:2018atq,Biekotter:2022ovp}, and six-muon $Z$ decays through three dimuon resonances have been proposed for a Tera-$Z$ factory~\cite{Wang:2026jwz}. The two-unit decay $h\to aa\to(e\mu)(e\mu)$ of a real scalar has been analyzed~\cite{Evans:2019xer,Uttayarat:2025qjl}, including the recovery of collimated $e\mu$ pairs with an exhaustive pairing and an isolation that subtracts the partner lepton~\cite{Wang:2026emu}. A Higgs decay into three mediators also appears among the ultraviolet completions of ref.~\cite{Heeck:2025jfs}. To our knowledge, however, there is no experimental bound on any $(3,-3,0)$ process and no collider analysis of a flavor-violating six-lepton final state.

In this paper we show that published LHC multilepton data already constrain the Higgs decay to three same-sign electrons and three muons of the opposite sign, and we propose a dedicated search at the high-luminosity LHC (HL-LHC). Its six-lepton signal region reconstructs three resonances of equal mass. When one lepton is lost, two complete resonances remain, so that a five-lepton signal region retains sensitivity where the six-lepton selection loses soft decay products. The charge pattern follows from the selection rule. A real scalar that decays to $e^-\mu^+$ and $e^+\mu^-$ at equal rates would instead produce mostly mixed-charge configurations (section~\ref{sec:test}).

The paper is organized as follows. Section~\ref{sec:model} introduces the model, the decay widths and the constraints that apply to it. Section~\ref{sec:sim} describes the event simulation for the HL-LHC, section~\ref{sec:sel} the event selection and section~\ref{sec:bkg} the background estimate. Section~\ref{sec:stat} defines the statistical treatment and the systematic uncertainties, and section~\ref{sec:results} presents the projected limits and their dependence on the detector response and on the background model. Section~\ref{sec:run2} derives the limits from three Run-2 searches, and section~\ref{sec:concl} summarizes the results. Appendix~\ref{app:eff} documents the lepton efficiencies at low transverse momentum, and appendix~\ref{app:emul} the emulation of the Run-2 searches.

\section{Model and selection rule}
\label{sec:model}

\subsection{Lepton triality and the scalar \texorpdfstring{$\phi$}{phi}}
\label{sec:lag}

We add to the Standard Model (SM) a complex scalar $\phi$, a singlet under the gauge group, and impose a \Zthree\ symmetry under which the fields carry the charges of table~\ref{tab:charges}, equal for the left-handed doublets $L_i$ and the right-handed singlets $\ell_{Ri}$. Up to a \Zthree\ rotation of total lepton number, this is the lepton flavor triality of Ma~\cite{Ma:2010gs}, whose phenomenology has been studied in Higgs, $Z$ and $\tau$ decays~\cite{Cao:2011df,Bigaran:2022giz,Lichtenstein:2023vza}. Applied to a Majorana neutrino mass matrix, an exact \Zthree\ would allow only its $e\mu$ and $\tau\tau$ entries, which cannot reproduce the observed mixing. We therefore treat the \Zthree\ as a symmetry of the new charged-lepton interactions and the neutrino masses as a small breaking, whose effect on charged-lepton transitions is suppressed by the neutrino masses and negligible.

\begin{table}[tbp]
\centering
\begin{tabular}{lcccccc}
\hline
Field & $L_e,\ e_R$ & $L_\mu,\ \mu_R$ & $L_\tau,\ \tau_R$ & $\phi$ & $H$ & quarks, gauge bosons\\
\hline
\Zthree\ charge (mod 3) & 1 & $-1$ & 0 & 2 & 0 & 0\\
\hline
\end{tabular}
\caption{\label{tab:charges} \Zthree\ charges of the fields. The charge of each field equals its $L_e-L_\mu$ modulo 3, and $\phi$ carries $L_e-L_\mu=2$.}
\end{table}

The interactions relevant here are
\begin{equation}
\mathcal{L} \supset -\lambda_s|\phi|^4-\lambda_p\,(H^\dagger H)|\phi|^2
 -\Big[\frac{\kappa_0}{6}\phi^3+\frac{c_3}{6\Lambda}(H^\dagger H)\,\phi^3
 +\frac{c_R}{\Lambda}\,\phi\,\overline{L}_e H\mu_R+\frac{c_L}{\Lambda}\,\phi^*\,\overline{L}_\mu H e_R+\mathrm{h.c.}\Big],
\label{eq:lag}
\end{equation}
in addition to the kinetic and mass terms. Other \Zthree-invariant terms, such as $|\phi|^2\phi^3/\Lambda$ or the couplings of $\phi$ to $\overline{L}_\mu H\tau_R$ and $\overline{L}_\tau H e_R$, do not enter the decays studied here. We set the $\tau$ couplings to zero, a choice that is stable under radiative corrections because the remaining interactions conserve $L_\tau$. In unitary gauge, $H=(0,(v+h)/\sqrt2)^T$, and
\begin{equation}
\mathcal{L}\supset-\frac{g_3}{6}\,h\,\phi^3-\Big(1+\frac{h}{v}\Big)\,\phi\,\overline{e}\,(y_R P_R+y_L P_L)\,\mu+\mathrm{h.c.},
\label{eq:lagEW}
\end{equation}
with $g_3=c_3v/\Lambda$, $y_R=c_Rv/(\sqrt2\Lambda)$ and $y_L=c_L^*v/(\sqrt2\Lambda)$, together with $\kappa=\kappa_0+c_3v^2/(2\Lambda)$ for the cubic term and a term $-g_3h^2\phi^3/(12v)$. All interactions conserve $L_e+L_\mu$, while the cubic terms carry six units of $L_e-L_\mu$ and break $\mathrm{U}(1)_{L_e-L_\mu}$ to $\mathbb{Z}_6$. The element of order two of this $\mathbb{Z}_6$, $(-1)^{L_e-L_\mu}=(-1)^{L_e+L_\mu}$, is implied by the conservation of $L_e+L_\mu$, so that the new selection rule is a \Zthree. A transition with $\Delta L_e=-\Delta L_\mu=n$ changes $L_e-L_\mu$ by $2n$ and is allowed only for $n\in3\mathbb{Z}$. Equation~\eqref{eq:lagEW} realizes $n=3$.

\subsection{Decay widths and the six-lepton branching ratio}
\label{sec:widths}

For $\lambda_p\kappa=0$ the decay $h\to\phi\phi\phi$ proceeds through the contact term alone, since the $\phi$-exchange diagrams require both couplings, and
\begin{equation}
\Gamma(h\to\phi\phi\phi)=\frac{g_3^2\,m_h}{3072\,\pi^3}\,F(\mphi),\qquad
\Gamma(\phi\to e^-\mu^+)=\frac{(|y_L|^2+|y_R|^2)\,\mphi}{16\pi},
\label{eq:widths}
\end{equation}
where $F$ is the phase space of three particles of mass $\mphi$ relative to that of massless ones, and $\Gamma(h\to\phi^*\phi^*\phi^*)$ equals the first width. Both widths agree with those of our model implementation within its 0.1\% integration uncertainty. With the $\tau$ couplings set to zero, $e^-\mu^+$ is the only two-body decay of $\phi$ in eq.~\eqref{eq:lagEW}, so that $\mathcal{B}(\phi\to e^-\mu^+)\simeq1$ for any nonzero Yukawa coupling. The six-lepton branching ratio is
\begin{equation}
\Bsix=\frac{2\,\Gamma(h\to\phi\phi\phi)}{\Gamma_h}\,\mathcal{B}(\phi\to e^-\mu^+)^3,
\label{eq:Bsix}
\end{equation}
with the SM width $\Gamma_h=4.07$~MeV~\cite{Denner:2011mq}. Table~\ref{tab:bench} gives $F$ and the coupling that yields $\Bsix=10^{-6}$ for the eight masses of this study. Because $F$ falls steeply as $3\mphi$ approaches $m_h$, from $F=0.306$ at $\mphi=25$~GeV to $0.057$ at 35~GeV and $0.004$ at 40~GeV, the coupling required for a given $\Bsix$ rises by an order of magnitude between 8 and 40~GeV. We quote limits on $\Bsix$ for prompt decays dominated by the contact interaction and translate them into $g_3$ and into the scale $\Lambda/|c_3|=v/g_3$. Other production amplitudes would change the three-body kinematics and hence the efficiency.

\begin{table}[tbp]
\centering
\begin{tabular}{lcccccccc}
\hline
$\mphi$ [GeV] & 8 & 12 & 15 & 20 & 25 & 30 & 35 & 40\\
\hline
$F(\mphi)$ & 0.866 & 0.747 & 0.646 & 0.472 & 0.306 & 0.162 & 0.057 & 0.0038\\
$10^{3}g_3$ & 1.34 & 1.44 & 1.55 & 1.81 & 2.25 & 3.09 & 5.22 & 20.2\\
$\Lambda/|c_3|$ [TeV] & 184 & 171 & 159 & 136 & 109 & 80 & 47 & 12\\
\hline
\end{tabular}
\caption{\label{tab:bench} Three-body phase-space factor $F$ of eq.~\eqref{eq:widths}, and the coupling $g_3$ and scale $\Lambda/|c_3|=v/g_3$ that give $\Bsix=10^{-6}$ with $\mathcal{B}(\phi\to e^-\mu^+)=1$.}
\end{table}

\subsection{Range of validity and existing constraints}
\label{sec:constraints}

For $\kappa\neq0$, $\langle\phi\rangle=0$ is the minimum along the $\phi$ direction at fixed $\langle H\rangle$ if $|\kappa|^2\le36\lambda_s\mphi^2$, while the global stability of the potential depends on the completion above $\Lambda$. The Yukawa couplings enter the signal only through the lifetime of $\phi$. For $y_R=3\times10^{-5}$ and $y_L=0$, $\phi$ has $c\tau=1.4$~$\mu$m at $\mphi=8$~GeV and $0.44$~$\mu$m at 25~GeV, so that its decays are prompt. Much smaller couplings lead to displaced decays, which the impact-parameter requirements of the searches considered here would reject (section~\ref{sec:concl}).

The selection rule forbids the one- and two-unit transitions, $\mu\to e\gamma$, $\mu\to3e$, $\mu\to e$ conversion and muonium-antimuonium conversion, up to the breaking by the neutrino masses. Flavor-conserving observables receive contributions at second order in the Yukawa couplings. Couplings $|y|\lesssim10^{-4}$ shift the anomalous magnetic moments by amounts of order $|y|^2m_\mu^2/(16\pi^2\mphi^2)<10^{-13}$, and $\phi$ exchange modifies $e^+e^-\to\mu^+\mu^-$ at a relative level of order $|y|^2/e^2\lesssim10^{-7}$. Since $\phi$ is a gauge singlet with couplings to leptons of this size, it is produced at colliders through the Higgs boson. For $\Bsix\lesssim10^{-5}$ the new decays change the Higgs width by less than $10^{-5}$ of its value, far below the sensitivity of Higgs measurements.

\subsection{Testing the selection rule}
\label{sec:test}

A portal coupling $\lambda_p$ would add the decay $h\to\phi\phi^*\to e^-\mu^+e^+\mu^-$, which conserves $L_e$ and $L_\mu$, with width $(\lambda_pv)^2\beta/(16\pi m_h)$, where $\beta=(1-4\mphi^2/m_h^2)^{1/2}$. For $\Bsix=10^{-6}$ the two decays are equally frequent at $\lambda_p\simeq2\times10^{-5}$. The charge pattern of the six-lepton signal is fixed by the selection rule, but on its own it does not establish the symmetry~\cite{Heeck:2016xwg}. A real scalar $a$ with an $ha^3$ coupling and decays $a\to e^\mp\mu^\pm$ of equal rates, i.e.\ without a residual symmetry, gives three electrons of one charge and three muons of the other in only $2\times(1/2)^3=1/4$ of its six-lepton decays and mixed-charge configurations in the remaining $3/4$. It also allows one- and two-unit transitions, whereas a \Zthree\ predicts the aligned pattern only. Against this benchmark, the absence of mixed-charge six-lepton events, together with the absence of one- and two-unit CLFV, would point to the triality selection rule. Charge-resolved categories have been proposed for a real $e\mu$-violating scalar at FCC-ee~\cite{Deka:2026dys}.

\section{Event simulation}
\label{sec:sim}

\subsection{Signal}
\label{sec:simsig}

We implemented the model in FeynRules~2.3~\cite{Alloul:2013bka}, exported it to the Universal FeynRules Output (UFO) format~\cite{Degrande:2011ua}, and generated events at leading order (LO) with MadGraph5\_aMC@NLO~3.5.12~\cite{Alwall:2014hca} and the NNPDF2.3 LO parton distributions~\cite{Ball:2012cx}. Gluon fusion (ggF) uses the effective $ggh$ vertex of the heavy-top limit with fixed scales $\mu_R=\mu_F=m_h/2$. Electroweak $hjj$ production, i.e.\ vector-boson fusion (VBF) and $Vh$ with hadronic $V$ decays, is generated as $pp\to hjj$ at order $\alpha_s^0$ with a dynamical scale and with jets of transverse momentum $p_T>20$~GeV, pseudorapidity $|\eta|<5$ and separation $\Delta R_{jj}>0.4$. Both decay modes, $\phi\phi\phi$ and $\phi^*\phi^*\phi^*$, are generated with the full decay chain, and showering and hadronization use \textsc{Pythia}~8.316~\cite{Bierlich:2022pfr}. At $\sqrt s=14$~TeV we generated $5\times10^4$ ggF and $2\times10^4$ electroweak events for $\mphi=8$, 12, 15, 20, 25, 30, 35 and 40~GeV, with a generator filter that requires four leptons with $p_T>2$~GeV and $|\eta|<2.8$. The ggF rate is normalized to the next-to-next-to-next-to-leading-order (N$^3$LO) cross section of 54.10~pb for $m_h=125$~GeV~\cite{LHCHWG:2026jav}. Electroweak production adds 6\% to the produced signal at LO with these jet requirements, while the inclusive VBF cross section alone is 8\% of the ggF one~\cite{LHCHWG:2026jav}. Leptonic $Vh$ and $t\bar th$ production are omitted, which makes the signal estimate conservative. For the reinterpretation of Run-2 searches (section~\ref{sec:run2}) the same samples were generated at $\sqrt s=13$~TeV, with the ggF rate normalized to 48.04~pb~\cite{LHCHWG:2026jav}.

\subsection{Detector response and lepton efficiencies}
\label{sec:det}

The detector response at the HL-LHC is simulated with \textsc{Delphes}~3~\cite{deFavereau:2013fsa} using the CMS Phase-2 parametrization at an average pileup of 200, and jets are clustered with the anti-$k_t$ algorithm~\cite{Cacciari:2008gp}. Because many signal leptons are soft, we extended the lepton reconstruction down to $p_T=3$ (2)~GeV for electrons (muons) with the plateau efficiencies of the parametrization, 0.95 for $|\eta|<1.5$ and 0.85 beyond. On top of these, we apply the efficiency relative to the plateau taken from CMS and ATLAS measurements, with an assumed value for electrons at 7--10~GeV. Appendix~\ref{app:eff} documents these values and their sources. We assume that the Run-2 values hold for the Phase-2 detectors~\cite{CMS:2017lum} at a pileup of 200, including for close-by $e\mu$ pairs.

For every event we sum over the possible identification outcomes of the selected leptons and repeat the selection for each of them, so that a lost lepton moves an event from the six- to the five-lepton region instead of removing it. This raises the yield of the five-lepton region by 8--23\% and leaves that of the six-lepton region unchanged. For the Run-2 reinterpretations we use \textsc{Delphes} without pileup and with unit lepton efficiency, and apply the lepton and trigger efficiencies of the experiments afterwards (appendix~\ref{app:emul}).

\subsection{Background samples}
\label{sec:simbkg}

The backgrounds with several prompt or nonprompt leptons were simulated with the same chain: dileptonic $t\bar t$ including $\tau$ leptons ($6\times10^7$ events, i.e.\ 3.0 events at $3\,\abinv$ per simulated event), $t\bar tW$ and $t\bar tH$ ($4.5\times10^6$ each), $t\bar t\ell\ell$ ($1.8\times10^6$), $t\bar tt\bar t$ ($3\times10^5$), triboson production ($1.5\times10^6$), and four-lepton production with $\tau$ leptons ($10^6$), all normalized to their LO cross sections. Dedicated samples with the decays $Z\to\tau\tau$ and $h\to4\tau$ forced at the matrix-element level ($2\times10^5$ events each of $ZZZ$, $WZZ$ and $Wh$/$Zh$) cover the prompt $\tau$ cascades of section~\ref{sec:bkg}.

\section{Event selection}
\label{sec:sel}

\subsection{Leptons and trigger}
\label{sec:objects}

Electrons (muons) are required to have $p_T>7$ (5)~GeV and $|\eta|<2.5$ (2.4), a transverse impact-parameter significance below 4 to reject leptons from $b$-hadron decays, and a charged-particle isolation sum within a cone of $\Delta R=0.3$ below 20\% of the lepton $p_T$. As in ref.~\cite{Wang:2026emu}, the isolation sum excludes the other selected leptons, because the electron and the muon from one $\phi$ are separated by only $\Delta R\simeq2\mphi/p_T^\phi$. Only charged particles enter the sum, because at a pileup of 200 the neutral energy in the cone of the selected signal leptons, 20~GeV on average, is comparable to their median $p_T$ of 18--19~GeV.

Events must pass an event-level OR of offline single-lepton and dilepton thresholds that serve as proxies for the Phase-2 trigger~\cite{Zabi:2020gjd}: $p_T>32$~GeV for a single electron, $p_T>24$~GeV for a single muon, and 25/12~GeV ($ee$), 17/8~GeV ($\mu\mu$) and 23/8~GeV ($e\mu$) for the leading and subleading leptons of a pair. In addition, the two leading leptons must exceed 20 and 10~GeV. The thresholds are applied as sharp offline requirements with a 1\% uncertainty on the plateau efficiency. The effect of raising all of them by 5~GeV is discussed in section~\ref{sec:response}.

\subsection{Signal regions}
\label{sec:sr}

The six-lepton signal region (SR6$\ell$) requires exactly three electrons of one charge and three muons of the opposite charge. The leptons are paired by minimizing the spread of the three $e\mu$ masses, and the event must satisfy $115<m_{6\ell}<130$~GeV with all pair masses within 2~GeV of their mean $\bar m$. Since six soft leptons are often not all reconstructed, the five-lepton signal region (SR5$\ell$) accepts three electrons and two muons, or two electrons and three muons, with the same charge pattern. It requires $m_{5\ell}<130$~GeV and two pair masses within 2~GeV of each other. Both regions finally require $|\bar m-\mphi|<2$~GeV. Neither charge pattern contains an opposite-sign same-flavor (OSSF) lepton pair.

\begin{figure}[tbp]
\centering
\includegraphics[width=0.49\textwidth]{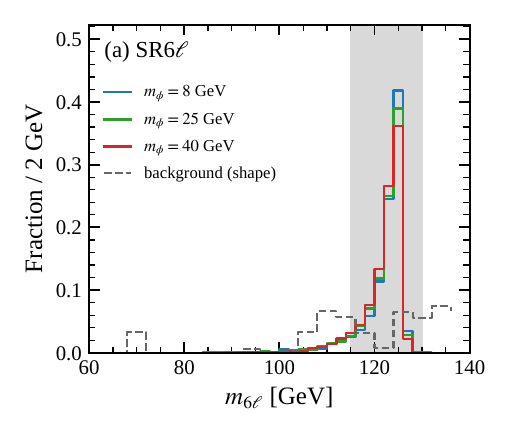}\hfill
\includegraphics[width=0.49\textwidth]{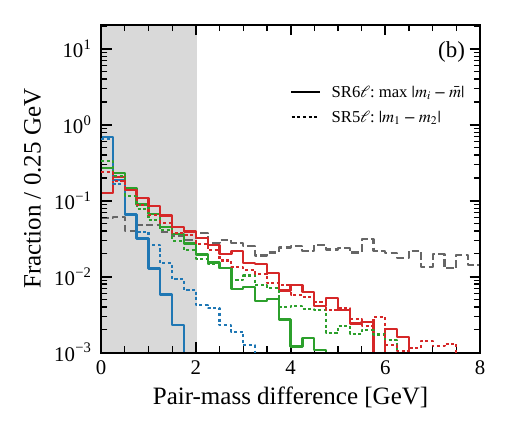}\\[3mm]
\includegraphics[width=0.85\textwidth]{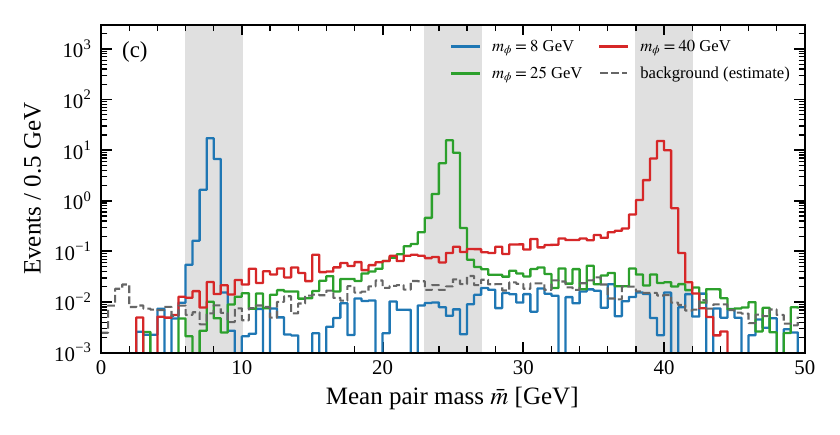}
\caption{\label{fig:mass} Reconstruction of the triple resonance for $\mphi=8$, 25 and 40~GeV (ggF), each distribution shown before its own requirement. (a) $m_{6\ell}$ of events with the SR6$\ell$ charge pattern. (b) Pair-mass agreement after the $m_{6\ell}$ ($m_{5\ell}$) requirement: max$|m_i-\bar m|$ in SR6$\ell$ and $|m_1-m_2|$ in SR5$\ell$. (c) Mean pair mass after all requirements except the mass window, in events at $3\,\abinv$ for $\Bsix=10^{-6}$. Dashed: background with the impact-parameter and isolation requirements removed, summed over the simulated processes and normalized to unit area in (a) and (b) and to the estimated background per window in (c). Shaded: the requirements.}
\end{figure}

Figure~\ref{fig:mass} shows each mass variable before its own requirement. In SR6$\ell$, 92\% of the signal events fall into the $m_{6\ell}$ window, and 81--100\% of the events in either region pass the pair-mass requirements, compared with 4\% and 29\% of the background with the impact-parameter and isolation requirements removed. The mean pair mass has a resolution of 0.3--0.9~GeV.

\subsection{Signal efficiency}
\label{sec:cutflow}

Table~\ref{tab:cutflow} follows ggF events through the selection. The largest loss comes from the requirement of five reconstructed leptons above the $p_T$ thresholds, which keeps 27\% of the events at $\mphi=8$~GeV and 53\% at 40~GeV, because the boosted decay of a light $\phi$ often leaves one lepton below threshold. The equal-mass requirement costs nothing at 8~GeV but 19\% at 40~GeV, because the absolute mass resolution grows with the pair mass while the tolerance is fixed at 2~GeV. The low-$p_T$ efficiencies reduce SR6$\ell$ by 29\% at 8~GeV, and the migration of events that lose one lepton keeps SR5$\ell$ at 83--95\% of its plateau yield. As expected from the decay kinematics, the total signal efficiency rises from 17\% at $\mphi=8$~GeV to 25--26\% at 35--40~GeV. Near threshold each lepton carries about $\mphi/2$, whereas a light, boosted $\phi$ shares its energy unevenly between its two leptons. The pairing agrees with the generated one in at least 98\% of the selected SR6$\ell$ events and in 90--99\% of the SR5$\ell$ events.

\begin{table}[tbp]
\centering
\begin{tabular}{lcccccc}
\hline
 & \multicolumn{2}{c}{8 GeV} & \multicolumn{2}{c}{25 GeV} & \multicolumn{2}{c}{40 GeV}\\
 & SR6$\ell$ & SR5$\ell$ & SR6$\ell$ & SR5$\ell$ & SR6$\ell$ & SR5$\ell$\\
\hline
Generator filter          & \multicolumn{2}{c}{86.7} & \multicolumn{2}{c}{89.5} & \multicolumn{2}{c}{89.2}\\
$\ge5$ leptons, $p_T$, $\eta$ & \multicolumn{2}{c}{26.9} & \multicolumn{2}{c}{40.1} & \multicolumn{2}{c}{52.7}\\
+ impact parameter        & \multicolumn{2}{c}{26.9} & \multicolumn{2}{c}{40.0} & \multicolumn{2}{c}{52.6}\\
+ isolation               & \multicolumn{2}{c}{22.7} & \multicolumn{2}{c}{34.3} & \multicolumn{2}{c}{46.9}\\
Charge pattern            & 5.12 & 17.5 & 10.3 & 24.0 & 19.8 & 27.0\\
+ trigger, leading $p_T$  & 5.02 & 17.1 & 9.92 & 22.7 & 19.0 & 24.9\\
+ $m_{6\ell}$ ($m_{5\ell}$) & 4.64 & 17.1 & 9.09 & 22.7 & 17.5 & 24.9\\
+ equal pair masses       & 4.63 & 16.8 & 8.34 & 20.1 & 14.2 & 20.8\\
+ $|\bar m-\mphi|<2$~GeV  & 4.63 & 16.3 & 8.27 & 18.3 & 13.5 & 16.4\\
$\times$ low-$p_T$ efficiency & 3.31 & 13.6 & 5.86 & 15.9 & 9.77 & 15.5\\
\hline
Correct pairing           & 99.8 & 99.1 & 98.4 & 92.8 & 98.0 & 90.2\\
\hline
\end{tabular}
\caption{\label{tab:cutflow} Selection efficiency of ggF signal events at the HL-LHC, in percent of the produced events ($5\times10^4$ per mass). From the charge pattern on, the two columns of each mass refer to SR6$\ell$ and SR5$\ell$. All rows except the last two count simulated events with the plateau efficiencies. The next-to-last row includes the low-$p_T$ efficiencies and the migration between the regions, and the last row gives the fraction of selected events whose pairing agrees with the generated one.}
\end{table}

\section{Background estimation}
\label{sec:bkg}

\subsection{Sources}
\label{sec:bkgsources}

No simulated background event passes the full selection in any mass window. Without neutrinos, no SM process yields three same-sign electrons together with three muons of the opposite sign. With neutrinos, prompt $\tau$ cascades can produce this pattern: $ZZZ\to6\tau\to3e^-3\mu^++12\nu$ has a branching fraction of $2.3\times10^{-9}$ including the charge-conjugate mode~\cite{ParticleDataGroup:2024cfk}, and $WZZ$ and $Vh$ production with $Z\to\tau\tau$ and $h\to4\tau$ can reach the five-lepton pattern. No event of the dedicated samples passes the full selection, which bounds their contribution to $7\times10^{-4}$ ($3\times10^{-4}$) events in SR6$\ell$ (SR5$\ell$) at 68\% confidence level (CL). The remaining background consists of nonprompt leptons, mostly from $b$-hadron decays, in combination with prompt leptons and charge-misidentified electrons. Misidentified light hadrons, which \textsc{Delphes} does not simulate, are added as described in section~\ref{sec:factor}.

\subsection{Factorized estimate}
\label{sec:factor}

For each nonprompt process and signal region we factorize the selection into the charge pattern, counted with the full lepton requirements, and the efficiency of the mass requirements, measured with the impact-parameter and isolation requirements removed:
\begin{equation}
N_{\mathrm{SR}}=N_{\mathrm{pat}}\,\varepsilon_{\mathrm{kin}}.
\label{eq:factor}
\end{equation}
Here $N_{\mathrm{pat}}$ counts events with the signal charge pattern after the full lepton selection, and $\varepsilon_{\mathrm{kin}}$ is the fraction of pattern events that pass the mass requirements in the relaxed sample. Summed over the nonprompt processes and counted without the migration between the regions, the full selection keeps 6 of 6960 relaxed five-lepton pattern events and none of 145 six-lepton ones. Processes with fewer than five selected pattern events use this pooled ratio, whose statistical uncertainty (41\% in SR5$\ell$) enters as one nuisance parameter shared by all of them. In the relaxed sample, 57--59\% of the leptons originate from $b$ hadrons and 31--34\% are prompt. Where no relaxed event falls into a window, the 68\% CL upper bound on $\varepsilon_{\mathrm{kin}}$ is used as the yield with a 100\% uncertainty. Processes whose pattern leptons are prompt ($\tau$ cascades) use their own counts without the pooled ratio. Electron charge misidentification is emulated with probabilities of $2\times10^{-4}$ and $1.5\times10^{-3}$ in the barrel and the endcaps. Misidentified light hadrons are assumed to contribute as much as the heavy-flavor estimate, with a 100\% uncertainty~\cite{ATLAS:2022swp,CMS:2022nty}. This contribution is an assumption, not a measurement.

Table~\ref{tab:bkg} gives the composition of the background at $\mphi=25$~GeV, and table~\ref{tab:yields} the totals at all masses. In this model the nominal background is 0.11--0.35 events per mass window, dominated by dileptonic $t\bar t$ production and by the light-hadron term. The SR6$\ell$ background is the same at all masses, because it consists of upper bounds and of the light-hadron term derived from them.

\begin{table}[tbp]
\centering
\begin{tabular}{lcc}
\hline
Process & SR6$\ell$ & SR5$\ell$\\
\hline
$t\bar t$ (dileptonic)          & $0.029^\dagger$ & 0.134\\
$t\bar tH$                      & $0.0031^\dagger$ & 0.0014\\
$t\bar tW$                      & $0.0025^\dagger$ & 0.0002\\
$t\bar t\ell\ell$               & $0.0016^\dagger$ & 0.0002\\
$t\bar tt\bar t$                & $0.0013^\dagger$ & 0.0002\\
Triboson, four-lepton (nonprompt) & $0.0002^\dagger$ & $0.00002^\dagger$\\
$ZZZ$, $WZZ$, $Vh$ ($\tau$ cascades) & $0.0007^\dagger$ & $0.0003^\dagger$\\
Charge misidentification        & $0.00002^\dagger$ & 0.0002\\
Light-hadron misidentification  & 0.038 & 0.137\\
\hline
Total                           & 0.076 & 0.273\\
\hline
\end{tabular}
\caption{\label{tab:bkg} Background in the $\mphi=25$~GeV windows at $3\,\abinv$. Entries marked with $^\dagger$ are 68\% CL upper bounds used as the yield with a 100\% uncertainty.}
\end{table}

\subsection{Validation in a four-lepton control pattern}
\label{sec:control}

The factorization assumes that the mass requirements are equally efficient with the full and the relaxed lepton selection. We test this assumption in a four-lepton control pattern with two same-sign electrons and two muons of the opposite sign, in which the full selection retains enough events and the leptons originate to 50\% from $b$ hadrons and to 41\% from prompt sources. In this pattern the ratio $C$ of the mass-requirement efficiencies with the full and the relaxed lepton selection is $0.35\pm0.17$ summed over the processes, $0.43\pm0.23$ ($0.48\pm0.24$) when only the impact-parameter (isolation) requirement is removed, and $0.19\pm0.19$ for $t\bar t$ alone. Inside the five-lepton pattern, none of the 6 fully selected events passes $m_{5\ell}<130$~GeV, compared with 1.7 events expected from the relaxed efficiency of 29\%, an outcome with a probability of 13\%. We report the difference observed in the control pattern, use the uncorrected factorized estimate in both signal regions and do not extrapolate the control-pattern result to them.

\section{Statistical treatment and uncertainties}
\label{sec:stat}

\subsection{Likelihood and limits}
\label{sec:likelihood}

We build a likelihood with the two signal regions as channels in the HistFactory framework~\cite{Cranmer:2012sba}, implemented in pyhf~\cite{Heinrich:2021gyp},
\begin{equation}
L(\mu,\theta)=\prod_{c\in\{6\ell,5\ell\}}\mathrm{Pois}\big(n_c\,\big|\,\mu\,s_c(\theta)+b_c(\theta)\big)\prod_k\pi_k(\theta_k),
\label{eq:like}
\end{equation}
where $\mu$ scales the signal yields $s_c$ of a reference value of $\Bsix$, $b_c$ are the background yields and $\pi_k$ are the constraint terms of the nuisance parameters $\theta_k$. The constraints are of log-normal type for the normalization uncertainties, including the pooled background ratio, Gaussian for the statistical uncertainty of the simulated signal, and Gamma distributions for that of the simulated backgrounds. With a background far below one event, the measurement is a count of a few events, and we compute the CL$_s$~\cite{Junk:1999kv,Read:2002hq} upper limit exactly for every outcome $(n_{6\ell},n_{5\ell})$. The outcomes are ordered by the likelihood-ratio test statistic at the nominal yields,
\begin{equation}
t_\mu(n)=2\mu S-2\sum_c n_c\ln\Big(1+\frac{\mu\,s_c}{b_c}\Big),\qquad S=\sum_c s_c,
\label{eq:tstat}
\end{equation}
and the probabilities $p_{s+b}(\mu)$ and $p_b$ of an outcome at least as background-like as the observed one are Poisson sums averaged over 4000 draws of the nuisance parameters from their constraints~\cite{Cousins:1991qz}. The upper limit is the value of $\mu$ at which CL$_s=p_{s+b}/p_b=0.05$, which we also express as a number of signal events, $N_{95}$. Without uncertainties the limit for the outcome $(0,0)$ is $N_{95}=-\ln0.05=3.00$, which our implementation reproduces, and the uncertainties raise it to 3.09--3.10 events.

The expected limit is the median of the upper-limit distribution under the background-only hypothesis, and its $\pm1\sigma$ and $\pm2\sigma$ bands are the 15.9--84.1\% and 2.3--97.7\% quantiles. Because the outcomes are discrete, each quantile is the limit of an individual outcome. Table~\ref{tab:outcomes} lists the most probable outcomes at $\mphi=25$~GeV. The outcome without events has a probability of 67\% and gives the strongest limit. The median and the $-1\sigma$ and $-2\sigma$ quantiles therefore coincide with it, and the bands extend only upward. At 8 and 12~GeV no event occurs in more than 84\% of the outcomes, so that the $\pm1\sigma$ band closes.

\begin{table}[tbp]
\centering
\begin{tabular}{ccccc}
\hline
$(n_{6\ell},n_{5\ell})$ & Probability & Cumulative & $N_{95}$ & $10^{8}\,\Bsix$ limit\\
\hline
(0,0) & 0.675 & 0.675 & 3.09 & 8.10\\
(0,1) & 0.202 & 0.876 & 4.36 & 11.4\\
(1,0) & 0.054 & 0.931 & 4.60 & 12.0\\
(0,2) & 0.036 & 0.966 & 5.60 & 14.7\\
(1,1) & 0.019 & 0.985 & 6.08 & 15.9\\
(2,0) & 0.003 & 0.988 & 6.15 & 16.1\\
(0,3) & 0.005 & 0.993 & 6.89 & 18.0\\
\hline
\end{tabular}
\caption{\label{tab:outcomes} Most probable background-only outcomes at $\mphi=25$~GeV, ordered by their 95\% CL upper limit, given in signal events ($N_{95}$) and on $\Bsix$. The median and the $-1\sigma$ and $-2\sigma$ quantiles fall on $(0,0)$, the $+1\sigma$ quantile on $(0,1)$ and the $+2\sigma$ quantile on $(1,1)$.}
\end{table}

\subsection{Systematic uncertainties}
\label{sec:syst}

Table~\ref{tab:syst} lists the uncertainties of the HL-LHC likelihood and their impact on the median expected limit. The integrated luminosity is known to 1\%~\cite{Cepeda:2019klc}. The 1\% lepton and trigger uncertainties cover the plateau efficiencies, while the low-$p_T$ efficiencies relative to the plateau carry the uncertainties of appendix~\ref{app:eff}, varied coherently for all leptons. The mass windows are varied by $\pm10\%$ to cover the resolution. The ggF cross section has an uncertainty of $^{+4.7}_{-7.4}\%$ and the electroweak production one of 2.4\%~\cite{LHCHWG:2026jav}. The background cross-section uncertainties are 6\% for $t\bar t$, 13\% for $t\bar tW$, 11\% for $t\bar t\ell\ell$, 10\% for $t\bar tH$ and the four-lepton process, 15\% for triboson production, and 20\% for $t\bar tt\bar t$ and the $\tau$-cascade samples. The background method carries at least 30\% per process and the 41\% of the pooled ratio, the light-hadron term 100\% and the charge misidentification 50\%. In total, the uncertainties raise the limit by 3.0--3.2\%, mostly through the low-$p_T$ lepton efficiencies (1.1--1.5\%) and the signal cross section (1.4\%). The background uncertainties have no visible impact, because the limit for zero observed events does not depend on the background.

\begin{table}[tbp]
\centering
\begin{tabular}{lcc}
\hline
Source & Uncertainty & Impact [\%]\\
\hline
Integrated luminosity & 1\% & $<0.05$\\
Lepton efficiency, plateau & 1\%/lepton & 0.3--0.4\\
Trigger, plateau & 1\% & $<0.05$\\
Low-$p_T$ lepton efficiency & appendix~\ref{app:eff} & 1.1--1.5\\
Mass resolution & window $\pm10\%$ & 0.0--0.1\\
Signal cross section & ggF $^{+4.7\%}_{-7.4\%}$, VBF/$Vh$ 2.4\% & 1.4\\
Background cross sections & 6--20\% & $<0.05$\\
Background method, pooled ratio & $\ge30\%$, 41\% & $<0.05$\\
Light-hadron misidentification & 100\% & $<0.05$\\
Charge misidentification & 50\% & $<0.05$\\
Simulation statistics & section~\ref{sec:likelihood} & $<0.05$\\
\hline
All & & 3.0--3.2\\
\hline
\end{tabular}
\caption{\label{tab:syst} Systematic uncertainties of the HL-LHC likelihood and their impact on the median expected limit over $\mphi=8$--40~GeV (hybrid CL$_s$; limit with minus limit without the uncertainty, relative to the limit with it).}
\end{table}

\subsection{Cross-check with pseudo-experiments}
\label{sec:toys}

Frequentist pseudo-experiments with the test statistic $\tilde q_\mu$~\cite{Cowan:2010js} were generated for the median outcome, with the nuisance parameters at their conditional fit to the data~\cite{ATLAS:2011tau}, $5\times10^3$ pseudo-experiments per signal strength and three random seeds at 8, 25 and 40~GeV. Without uncertainties they give 3.01--3.03 signal events, within 1.3\% of the integrated result. With the uncertainties they give 2.79--2.81 events, 10\% below it. The fit to zero events pulls the signal efficiency down, and the auxiliary measurements of the pseudo-experiments scatter around the pulled value, which lowers $p_{s+b}$. We quote the integrated result, which is the more conservative one.

\section{Results at the HL-LHC}
\label{sec:results}

\subsection{Projected limits}
\label{sec:limits}

\begin{figure}[tbp]
\centering
\includegraphics[width=0.62\textwidth]{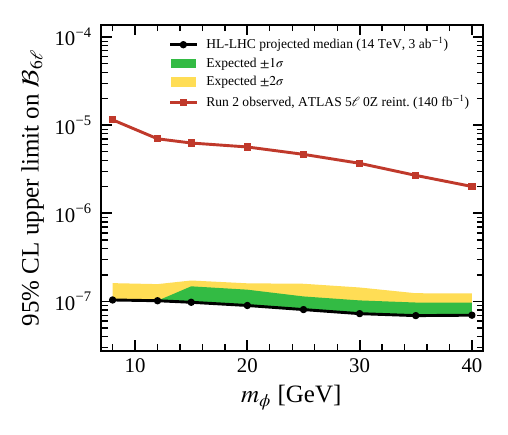}
\caption{\label{fig:br} Upper limits at 95\% CL on $\Bsix=\mathcal{B}(h\to\phi\phi\phi+\phi^*\phi^*\phi^*)\,\mathcal{B}(\phi\to e^-\mu^+)^3$. Black: projected median limit of the dedicated search at the HL-LHC ($\sqrt{s}=14$~TeV, $3\,\abinv$) with the $\pm1\sigma$ and $\pm2\sigma$ bands, i.e.\ the 15.9--84.1\% and 2.3--97.7\% quantiles of the upper-limit distribution under the background-only hypothesis. At every mass the median outcome, no event, gives the strongest limit, so that the $-1\sigma$ and $-2\sigma$ edges coincide with the median. At 8 and 12~GeV no event occurs in more than 84\% of the outcomes and the $\pm1\sigma$ band closes. Red: observed limit from our reinterpretation of the ATLAS five-lepton region without $Z$ candidate ($\sqrt{s}=13$~TeV, $140\,\fbinv$)~\cite{ATLAS:2025cdi}.}
\end{figure}

Table~\ref{tab:yields} gives the signal yields for $\Bsix=10^{-6}$, separated by production mode, together with the backgrounds. Table~\ref{tab:results} and figure~\ref{fig:br} give the limits. The projected median 95\% CL upper limit is $\Bsix<(0.69\text{--}1.04)\times10^{-7}$ over $\mphi=8$--40~GeV, where $\Bsix=10^{-6}$ would give 30--45 signal events over 0.11--0.35 background events. The two signal regions are complementary. SR5$\ell$ alone would give limits 24--62\% weaker and SR6$\ell$ alone 2.6--5.1 times weaker, because at low mass the five-lepton region recovers the events in which one soft lepton is lost. A signal would also determine $\mphi$ from the common pair mass, with a resolution of 0.3--0.9~GeV per event.

\begin{table}[tbp]
\centering
\begin{tabular}{rcccccc}
\hline
 & \multicolumn{2}{c}{$S_{6\ell}$} & \multicolumn{2}{c}{$S_{5\ell}$} & & \\
$\mphi$ [GeV] & ggF & $hjj$ & ggF & $hjj$ & $B_{6\ell}$ & $B_{5\ell}$\\
\hline
 8 &  5.37 & 0.49 & 22.09 & 1.78 & 0.076 & 0.032\\
12 &  5.53 & 0.53 & 22.41 & 1.86 & 0.076 & 0.058\\
15 &  6.08 & 0.58 & 23.08 & 1.87 & 0.076 & 0.148\\
20 &  7.61 & 0.72 & 24.07 & 1.96 & 0.076 & 0.167\\
25 &  9.92 & 0.88 & 26.95 & 2.09 & 0.076 & 0.273\\
30 & 11.92 & 0.99 & 27.56 & 2.02 & 0.076 & 0.203\\
35 & 14.25 & 1.09 & 26.99 & 2.00 & 0.076 & 0.152\\
40 & 15.85 & 1.20 & 25.23 & 1.86 & 0.076 & 0.146\\
\hline
\end{tabular}
\caption{\label{tab:yields} Expected signal yields at the HL-LHC ($\sqrt s=14$~TeV, $3\,\abinv$) for $\Bsix=10^{-6}$ from ggF and electroweak $hjj$ production, and background yields, in the windows of each mass.}
\end{table}

\begin{table}[tbp]
\centering
\begin{tabular}{rccccccc|cc}
\hline
 & \multicolumn{7}{c|}{HL-LHC, projected} & \multicolumn{2}{c}{Run 2, observed}\\
 & \multicolumn{3}{c}{$10^{8}\Bsix$} & \multicolumn{2}{c}{$10^{8}\Bsix$, one region} & & & & \\
$\mphi$ & median & $+1\sigma$ & $+2\sigma$ & SR6$\ell$ & SR5$\ell$ & $10^{3}g_3$ & $\frac{\Lambda}{|c_3|}$ [TeV] & $10^{6}\Bsix$ & $10^{3}g_3$\\
\hline
 8 & 10.4 & 10.4 & 16.2 & 53.5 & 12.9 & 0.43 & 570 & 11.5 & 4.5\\
12 & 10.2 & 10.2 & 15.8 & 51.8 & 12.7 & 0.46 & 535 &  7.0 & 3.8\\
15 &  9.8 & 14.9 & 17.3 & 47.2 & 12.4 & 0.48 & 508 &  6.3 & 3.9\\
20 &  9.0 & 13.6 & 16.1 & 37.7 & 11.9 & 0.54 & 453 &  5.7 & 4.3\\
25 &  8.1 & 11.4 & 15.9 & 30.3 & 11.1 & 0.64 & 384 &  4.7 & 4.9\\
30 &  7.3 & 10.3 & 14.4 & 24.3 & 10.4 & 0.83 & 295 &  3.7 & 5.9\\
35 &  6.9 &  9.7 & 12.4 & 20.2 & 10.5 & 1.37 & 179 &  2.7 & 8.6\\
40 &  7.0 &  9.7 & 12.4 & 18.3 & 11.4 & 5.35 &  46 &  2.0 & 28.7\\
\hline
\end{tabular}
\caption{\label{tab:results} Upper limits at 95\% CL. HL-LHC (14~TeV, $3\,\abinv$): projected median limit on $\Bsix$ with its $+1\sigma$ and $+2\sigma$ quantiles (the $-1\sigma$ and $-2\sigma$ quantiles equal the median), median limits with one signal region alone, and median limits on $g_3$ and $\Lambda/|c_3|$. Run 2: observed limits from our reinterpretation of the ATLAS five-lepton region without $Z$ candidate (13~TeV, $140\,\fbinv$), section~\ref{sec:run2}.}
\end{table}

\begin{figure}[tbp]
\centering
\includegraphics[width=0.62\textwidth]{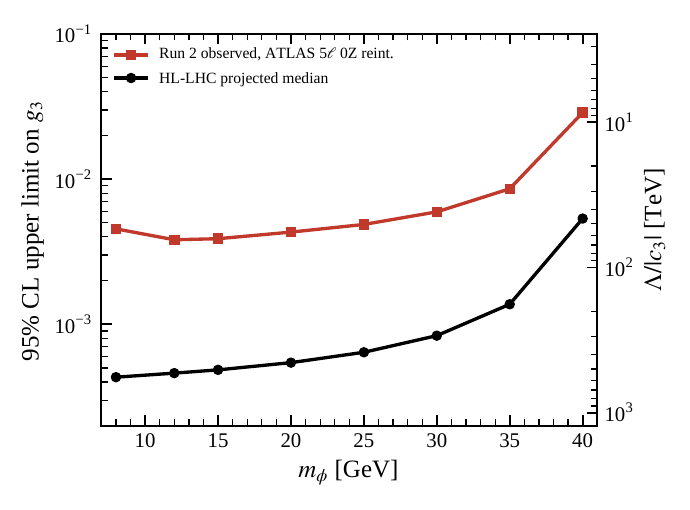}
\caption{\label{fig:coupling} Upper limits at 95\% CL on the coupling $g_3$ of eq.~\eqref{eq:lagEW} (left axis) and the corresponding lower limits on $\Lambda/|c_3|=v/g_3$ (right axis): projected median at the HL-LHC and observed limit from the Run-2 reinterpretation of section~\ref{sec:run2}.}
\end{figure}

The limits correspond to $g_3<4.3\times10^{-4}$ at 8~GeV and $g_3<5.3\times10^{-3}$ at 40~GeV, i.e.\ $\Lambda/|c_3|>570$ and 46~TeV (figure~\ref{fig:coupling}). The scale reach is large because the Higgs width is small: an operator suppressed by several hundred TeV still gives $\Bsix\sim10^{-7}$. Toward 40~GeV the coupling limit weakens faster than the limit on $\Bsix$, because the phase space of table~\ref{tab:bench} closes.

\subsection{Dependence on the lepton and trigger response}
\label{sec:response}

The projection relies on the soft-lepton efficiencies and the trigger thresholds assumed for the Phase-2 detectors. Table~\ref{tab:scen} gives the median expected limit at 8, 25 and 40~GeV with the signal yields, including the migration between the regions, recomputed event by event for other responses, and with the nominal background model and uncertainties. Lowering all low-$p_T$ lepton efficiencies by their uncertainties weakens the limit by 7--9\%, and raising them strengthens it by 5--7\%. Without any loss at low $p_T$ the limit would be 15--19\% stronger, which bounds the total effect of the low-$p_T$ efficiencies. Electrons taken from the four $\eta$ ranges of the CMS measurement, each divided by its own plateau and multiplied by the reconstruction efficiency relative to its plateau (appendix~\ref{app:eff}), weaken the limit by 4--5\%. This measured response stays within the $-1\sigma$ variation of the electron efficiencies, which weakens the limit by 5--7\%, and we therefore keep the nominal values. Lowering the assumed 7--10~GeV electron value to 0.70 costs 1--3\%.

The trigger has a larger effect at high mass. Raising every threshold of the single-lepton and dilepton OR by 5~GeV, to 37 and 29~GeV for single electrons and muons and to 30/17, 22/13 and 28/13~GeV for $ee$, $\mu\mu$ and $e\mu$, weakens the limit by 5\% at 8~GeV but by 33\% at 40~GeV. Near threshold, $3\mphi\simeq m_h$, the three scalars are almost at rest in the Higgs rest frame, and each lepton carries about $\mphi/2\simeq20$~GeV, close to the dilepton thresholds. At 40~GeV the ggF yields fall from 15.9 to 12.1 events in SR6$\ell$ and from 25.2 to 18.4 events in SR5$\ell$. The trigger uncertainty of table~\ref{tab:syst} covers only the plateau efficiency, so that the projection at the highest masses applies to the assumed thresholds. Multilepton triggers with lower thresholds would reduce this dependence.

\begin{table}[tbp]
\centering
\begin{tabular}{lccc}
\hline
Response & 8~GeV & 25~GeV & 40~GeV\\
\hline
$e$ and $\mu$ efficiencies $-1\sigma$ & $+9.3$ & $+8.8$ & $+6.8$\\
$e$ and $\mu$ efficiencies $+1\sigma$ & $-7.0$ & $-6.6$ & $-4.8$\\
$e$: CMS measurement by $|\eta|$, $\times$ reconstruction & $+4.6$ & $+4.3$ & $+4.4$\\
$e$ efficiencies $-1\sigma$ & $+7.4$ & $+7.0$ & $+5.2$\\
$e$ at 7--10~GeV: 0.70 & $+2.9$ & $+2.8$ & $+0.9$\\
Trigger thresholds $+5$~GeV & $+5.3$ & $+11.1$ & $+32.8$\\
No low-$p_T$ loss & $-18.9$ & $-17.8$ & $-15.1$\\
\hline
\end{tabular}
\caption{\label{tab:scen} Relative change (\%) of the median expected limit at the HL-LHC for alternative signal responses (section~\ref{sec:response} and appendix~\ref{app:eff}), with the nominal background model and uncertainties.}
\end{table}

\subsection{Dependence on the background model}
\label{sec:bkgdep}

Because the median outcome is zero events, the expected limit depends on the background only through the probability of that outcome. Relative to the nominal model, backgrounds two times larger change the median expected limit only at 25~GeV, by 36\%, where they move the median from $(0,0)$ to $(0,1)$. Backgrounds three times larger weaken it by at most 35\%, and ten times larger ones by 11--96\%, in steps that reflect the discrete median outcome. The reach of the search is therefore set by the efficiency for soft leptons and by the trigger thresholds rather than by the background estimate, as in searches for compressed spectra~\cite{Wang:2026wid,Wang:2026cxw}.

\section{Constraints from LHC Run-2 data}
\label{sec:run2}

\subsection{ATLAS five-lepton region without \texorpdfstring{$Z$}{Z} candidate}
\label{sec:atlas5l}

The ATLAS search for new physics in multilepton final states with $140\,\fbinv$ at 13~TeV contains a region with at least five leptons and no $Z$ candidate (5$\ell$\,0Z)~\cite{ATLAS:2025cdi}. This region applies no anomaly-detection requirement. Zero events were observed for $0.64\pm0.06$ expected, and the visible cross section is limited to $\sigma_{\mathrm{vis}}<0.0225$~fb~\cite{ATLAS:2025cdi,ATLAS:2025cdi_hepdata}. The six-lepton signal contains no OSSF pair and passes the $Z$ veto by construction, but the region requires all leptons to have $p_T>10$~GeV.

We applied the ATLAS event selection to the leptons of the 13~TeV signal samples, simulated with \textsc{Delphes} without pileup and with unit lepton efficiency, and then applied the lepton and trigger efficiencies of the ATLAS performance measurements (appendix~\ref{app:emul}). Table~\ref{tab:recast} lists the acceptance after each step and the final acceptance times efficiency, which rises from 0.038 at $\mphi=8$~GeV to 0.21 at 40~GeV for ggF. At 8~GeV the isolation removes 40\% of the events with five leptons in the acceptance, because the ATLAS isolation cones contain the partner lepton of each collimated pair. The identification and trigger efficiencies, which enter to the fifth or sixth power, remove about half of the remaining events. The signal uncertainty is 17--20\%.

\begin{table}[tbp]
\centering
\begin{tabular}{rccccccccc}
\hline
 & \multicolumn{4}{c}{ggF, cumulative} & & & & & \\
$\mphi$ & $\ge5\ell$ & overlap & isolation & $A\varepsilon$ & $A\varepsilon$ ($hjj$) & $S$ & $\delta S$ [\%] & $10^{6}\Bsix$ & $10^{3}g_3$\\
\hline
 8 & 0.150 & 0.140 & 0.083 & 0.038 & 0.036 & 0.27 & 20.4 & 11.5 & 4.5\\
12 & 0.158 & 0.151 & 0.125 & 0.060 & 0.080 & 0.44 & 18.5 &  7.0 & 3.8\\
15 & 0.167 & 0.162 & 0.138 & 0.067 & 0.094 & 0.49 & 18.0 &  6.3 & 3.9\\
20 & 0.191 & 0.183 & 0.155 & 0.074 & 0.103 & 0.54 & 17.6 &  5.7 & 4.3\\
25 & 0.235 & 0.227 & 0.191 & 0.090 & 0.124 & 0.66 & 17.8 &  4.7 & 4.9\\
30 & 0.303 & 0.293 & 0.243 & 0.114 & 0.147 & 0.83 & 16.9 &  3.7 & 5.9\\
35 & 0.409 & 0.396 & 0.325 & 0.157 & 0.186 & 1.14 & 16.9 &  2.7 & 8.6\\
40 & 0.507 & 0.490 & 0.402 & 0.210 & 0.232 & 1.52 & 16.6 &  2.0 & 28.7\\
\hline
\end{tabular}
\caption{\label{tab:recast} Reinterpretation of the ATLAS 5$\ell$\,0Z region. ggF acceptance after the requirement of five leptons in the kinematic and impact-parameter acceptance, after the overlap removal and after the isolation, with all leptons counted as identified; final acceptance times efficiency $A\varepsilon$ including the identification and trigger efficiencies, also for electroweak $hjj$ production; expected signal $S$ for $\Bsix=10^{-6}$ with $140\,\fbinv$ at 13~TeV and its relative uncertainty $\delta S$; observed 95\% CL upper limits on $\Bsix$ and $g_3$.}
\end{table}

Limits are computed with the hybrid CL$_s$ method of section~\ref{sec:likelihood} for a single channel with $n=0$ and $b=0.64\pm0.06$. Without uncertainties this method gives $N_{95}=3.00$ events, compared with $\sigma_{\mathrm{vis}}\times140\,\fbinv=3.15$ events. The comparison checks only the conversion of the published limit, and converting the published $\sigma_{\mathrm{vis}}$ limit directly gives limits 1.7--2.8\% weaker. An independent generator-level emulation with a minimal detector gives ggF acceptances higher by 8--19\%. This difference and the efficiency of close-by leptons under the isolation are the main limitations of the reinterpretation. The observed limits range from $\Bsix<1.15\times10^{-5}$ at $\mphi=8$~GeV to $2.0\times10^{-6}$ at 40~GeV, i.e.\ $\Lambda/|c_3|>54$ and 8.6~TeV. Since zero events were observed with a background below one event, the median expected limit equals the observed one.

\subsection{Other multilepton searches}
\label{sec:other}

The five-lepton region SR5L of the ATLAS search with at least four leptons in $139\,\fbinv$~\cite{ATLAS:2021yyr} has lower $p_T$ thresholds, but it removes both leptons of any pair closer than $\Delta R=0.6$ if one of them has $p_T<30$~GeV. Together with the removal of low-mass pairs, this rejects 94\% of the signal events with five preselected leptons at $\mphi=8$~GeV. With 21 events observed over $12.4\pm2.3$ expected, its observed limits are weaker than those of the 5$\ell$\,0Z region by factors of 4 to 65, and its expected limits by factors of 2 to 30 (table~\ref{tab:other}).

The CMS inclusive multilepton search with $138\,\fbinv$~\cite{CMS:2022nty} vetoes events with any lepton pair below 12~GeV or closer than $\Delta R=0.2$. Since four of the six signal leptons always contain a complete $e\mu$ pair, this veto strongly suppresses the acceptance, which is negligible at $\mphi=8$~GeV ($2\times10^{-4}$) and reduced at 12~GeV. At higher masses the signal enters the four-lepton category without OSSF pair, in which one event was observed over $1.9\pm1.4$ expected after the fit to the control regions. With the published lepton efficiency maps~\cite{CMS:2022nty_hepdata}, our emulation (appendix~\ref{app:emul}) gives limits that differ from those of the ATLAS reinterpretation by 2\% at 15~GeV and 5\% at 20~GeV, and that are weaker by factors of 1.3 to 3.5 at 12 and 25--40~GeV. With the pre-fit background of $3.9\pm1.5$ events the limits would be 8.5\% stronger. Flat efficiencies of 0.85 for electrons and 0.90 for muons, the upper end of the typical values quoted in ref.~\cite{CMS:2022nty}, would make them stronger by a factor of about two at 15--25~GeV, but the published maps give much lower efficiencies for the soft leptons of the signal.

\begin{table}[tbp]
\centering
\begin{tabular}{rccc|cccc}
\hline
 & \multicolumn{3}{c|}{ATLAS $\ge4\ell$, SR5L} & \multicolumn{4}{c}{CMS 4L, no OSSF pair}\\
$\mphi$ & $A\varepsilon$ & $10^{6}\Bsix$ obs. & exp. & $A\varepsilon$ & $S$ & $10^{6}\Bsix$ obs. & exp.\\
\hline
 8 & 0.004 & 746 & 346 & 0.0002 & 0.0015 & 2786 & 3577\\
12 & 0.035 & 77.7 & 38.0 & 0.028 & 0.20 & 20.3 & 26.1\\
15 & 0.080 & 34.1 & 16.7 & 0.092 & 0.67 & 6.2 & 7.9\\
20 & 0.110 & 24.7 & 12.1 & 0.095 & 0.69 & 6.0 & 7.7\\
25 & 0.122 & 22.2 & 10.9 & 0.094 & 0.69 & 6.0 & 7.7\\
30 & 0.133 & 20.4 & 10.0 & 0.094 & 0.69 & 6.0 & 7.7\\
35 & 0.139 & 19.4 & 9.5 & 0.092 & 0.68 & 6.1 & 7.9\\
40 & 0.156 & 17.1 & 8.4 & 0.079 & 0.59 & 7.0 & 9.0\\
\hline
\end{tabular}
\caption{\label{tab:other} Reinterpretation of two other Run-2 searches: ggF acceptance times efficiency $A\varepsilon$, expected CMS signal $S$ for $\Bsix=10^{-6}$ with $138\,\fbinv$, and observed and median expected 95\% CL upper limits on $\Bsix$. ATLAS: five-lepton region of ref.~\cite{ATLAS:2021yyr}. CMS: four-lepton category without OSSF pair of ref.~\cite{CMS:2022nty}, with the published efficiency maps and the post-fit background.}
\end{table}

\subsection{Comparison}
\label{sec:compare}

\begin{figure}[tbp]
\centering
\includegraphics[width=0.62\textwidth]{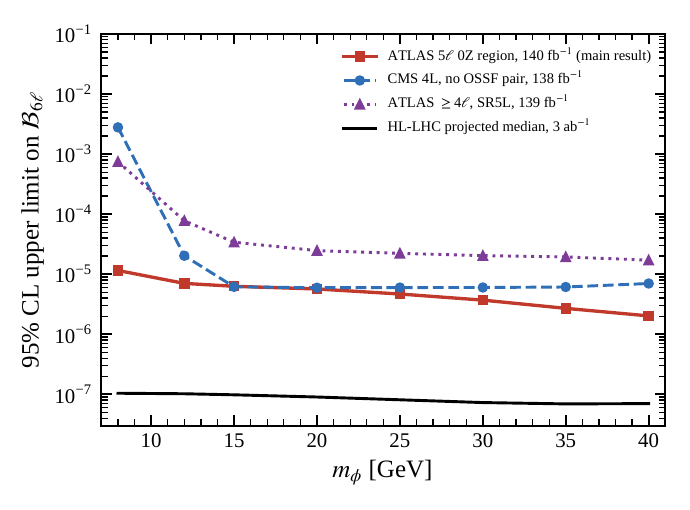}
\caption{\label{fig:run2} Observed upper limits at 95\% CL on $\Bsix$ from our reinterpretations of three Run-2 searches: the ATLAS five-lepton region without $Z$ candidate~\cite{ATLAS:2025cdi}, the CMS four-lepton category without OSSF pair~\cite{CMS:2022nty} and the ATLAS five-lepton region SR5L~\cite{ATLAS:2021yyr}. The projected median limit of the dedicated HL-LHC search is shown for comparison.}
\end{figure}

Figure~\ref{fig:run2} compares the three reinterpretations. The ATLAS 5$\ell$\,0Z region gives the strongest observed limit at all masses except 15~GeV, where the CMS category is 2\% stronger. We quote the ATLAS reinterpretation as the Run-2 result, because its emulation is validated in more detail (appendix~\ref{app:emul}) and it covers the low masses. We do not combine it with the CMS category. A combination would require the correlation of the signal uncertainties of the two emulations, including the shared cross-section uncertainty, and the constraint of the CMS background by its control regions, which our emulation does not reproduce. Multilepton searches have also been reinterpreted for flavor-violating scalars of $A_4$ models~\cite{Heinrich:2018nip} and for a light pseudoscalar coupled to muons~\cite{Wang:2026gkd}. The projected median HL-LHC limit lies 29 (at 40~GeV) to 111 (at 8~GeV) times below the observed limit of our ATLAS reinterpretation, because the dedicated search lowers the lepton thresholds and uses the common pair mass to keep the background below one event.

\section{Conclusions and outlook}
\label{sec:concl}

Under a residual \Zthree\ symmetry of electron and muon number, the smallest nonzero flavor change allowed in the electron-muon sector is three units, and the lepton-number-conserving class $(3,-3,0)$ has no probe in neutrinoless decays of a single charged lepton. Higgs boson decays provide a fully visible probe of this class. The vertex $h\phi^3$ is the leading single-Higgs vertex that changes $L_e-L_\mu$ in the retained effective theory, and the selection rule fixes the signal to three same-sign electrons, three muons of the opposite sign and three $e\mu$ pairs of equal mass.

The observed limit from our reinterpretation of the ATLAS five-lepton region in Run-2 data is $\Bsix<(0.20\text{--}1.15)\times10^{-5}$ for $\mphi=8$--40~GeV, and a CMS four-lepton category gives comparable limits at 15--20~GeV. A dedicated search that keeps electrons down to 7~GeV and muons down to 5~GeV and uses the common pair mass has a projected median limit of $\Bsix<(0.69\text{--}1.04)\times10^{-7}$ with $3\,\abinv$ at the HL-LHC, 29--111 times below these observed limits. At low mass it reaches $\Lambda/|c_3|\simeq570$~TeV, for Run-2 lepton efficiencies and trigger thresholds at a pileup of 200. Lower soft-lepton efficiencies within their uncertainties weaken the projection by 7--9\%, trigger thresholds raised by 5~GeV weaken it by up to 33\% at the highest mass, and backgrounds up to three times larger than the nominal model by at most 36\%.

Three extensions follow directly. The $\overline{\mu}\tau$ and $\overline{\tau}e$ couplings allowed by the same \Zthree\ open final states with $\tau$ leptons. Charge-resolved categories, including mixed-charge six-lepton events and $h\to\phi\phi^*$, would test the residual symmetry itself. Smaller Yukawa couplings motivate a dedicated search for displaced $e\mu$ vertices, in which the lepton-flavor composition~\cite{Wang:2026was} and precision timing~\cite{Butler:2019rpu,Wang:2026miy,Wang:2026zlf,Wang:2026ttt} provide further handles. A full detector simulation should confirm the low-$p_T$ lepton efficiencies at a pileup of 200, and multilepton triggers with low thresholds would secure the reach near $3\mphi\simeq m_h$.

\acknowledgments

This work was supported by the National Natural Science Foundation of China under Contract No.~12675142.

\paragraph{Data availability.} Some of the data that support the findings of this article are publicly available: the ATLAS and CMS results used for the reinterpretation and their HEPData records~\cite{ATLAS:2025cdi,ATLAS:2025cdi_hepdata,CMS:2022nty,CMS:2022nty_hepdata}. The lepton-efficiency tables, event yields and statistical-model inputs produced in this study are not publicly available. They are available upon reasonable request from the author.

\appendix

\section{Lepton efficiencies at low transverse momentum}
\label{app:eff}

Table~\ref{tab:eff} gives the efficiencies relative to the plateau of the \textsc{Delphes} parametrization (0.95 for $|\eta|<1.5$, 0.85 beyond). They are ratios to the plateau, not data-to-simulation scale factors.

Above 10~GeV the electron values are identification efficiencies of reconstructed electrons for the loose working point of the boosted-decision-tree identification without isolation, measured with $Z\to ee$ events in 2017 data (figure~26 of ref.~\cite{CMS:2020uim}). We take the $|\eta|<0.8$ values of the 10--20, 20--35 and 35--50~GeV bins (0.796, 0.836 and 0.888) and divide them by the mean of the 100--200 and 200--500~GeV bins (0.91), without merging bins. The other $\eta$ ranges give 0.87--0.91 at 10--20~GeV. The reconstruction efficiency, above 95\% from 10~GeV~\cite{CMS:2020uim}, is not part of this grid. At 7--10~GeV, where no CMS measurement exists, $0.80\pm0.10$ is an assumed value. It covers the ATLAS ratio for reconstruction and Loose identification, 0.88 (figures~2 and 8 of ref.~\cite{ATLAS:2019jvq}), and the low-$p_T$ electron uncertainty of the CMS $H\to4\ell$ analysis~\cite{CMS:2021ugl}. For muons the values follow the ATLAS Medium working point measured with $J/\psi$ events at $0.1<|\eta|<2.5$ (figure~13 of ref.~\cite{ATLAS:2020auj}), with the CMS reconstruction and identification efficiency above 96\%~\cite{CMS:2021ugl}.

\begin{table}[tbp]
\centering
\begin{tabular}{lcl}
\hline
$p_T$ [GeV] & Efficiency / plateau & Source\\
\hline
\multicolumn{3}{l}{Electrons}\\
7--10   & $0.80\pm0.10$ & assumed; covers ATLAS 0.88~\cite{ATLAS:2019jvq} and CMS~\cite{CMS:2021ugl}\\
10--20  & $0.88\pm0.03$ & CMS identification, $|\eta|<0.8$~\cite{CMS:2020uim}\\
20--35  & $0.92\pm0.02$ & CMS identification, $|\eta|<0.8$~\cite{CMS:2020uim}\\
35--50  & $0.97\pm0.01$ & CMS identification, $|\eta|<0.8$~\cite{CMS:2020uim}\\
$>50$   & 1 & \\
\hline
\multicolumn{3}{l}{Muons}\\
5--7    & $0.96\pm0.02$ & ATLAS Medium, $J/\psi$~\cite{ATLAS:2020auj}\\
7--10   & $0.99\pm0.01$ & ATLAS Medium, $J/\psi$~\cite{ATLAS:2020auj}\\
$>10$   & $1.00\pm0.005$ & ATLAS~\cite{ATLAS:2020auj}, CMS~\cite{CMS:2021ugl}\\
\hline
\end{tabular}
\caption{\label{tab:eff} Lepton efficiencies relative to the plateau used at the HL-LHC. The uncertainties are varied coherently in the likelihood.}
\end{table}

For the alternative responses of table~\ref{tab:scen}, the measured electron response takes the four $\eta$ ranges of figure~26 of ref.~\cite{CMS:2020uim} (0--0.8, 0.8--1.44, 1.57--2.0 and 2.0--2.5), each divided by its own plateau, and multiplies them by the reconstruction efficiency relative to its plateau. The latter is bounded by $0.95/0.98$ at 10--20~GeV and $0.96/0.98$ at 20--45~GeV (figure~4 and the summary of ref.~\cite{CMS:2020uim}), and the 7--10~GeV value stays at 0.80. The $\pm1\sigma$ variations shift all bins coherently by their uncertainties.

\section{Emulation of the Run-2 searches}
\label{app:emul}

\paragraph{ATLAS 5\texorpdfstring{$\ell$}{l}\,0Z region.} The region~\cite{ATLAS:2025cdi} requires at least five electrons or muons with $p_T>10$~GeV. Electrons must lie within $|\eta|<2.47$ outside $1.37<|\eta|<1.52$ and satisfy Loose identification and $|d_0|/\sigma_{d_0}<5$, and muons must lie within $|\eta|<2.5$ and satisfy Loose identification and $|d_0|/\sigma_{d_0}<3$. The leptons must be isolated in the tracker and the calorimeter, no OSSF pair may lie within 10~GeV of $m_Z$, and the event must pass a dilepton trigger. The $|z_0\sin\theta|<0.5$~mm requirement enters through the measured track-to-vertex-association efficiency of 97--99\%~\cite{ATLAS:2020auj}, which we also apply to electrons. The electron non-conversion requirement is not emulated, and its effect on the prompt signal electrons is covered by the 10\% allowance for the detector emulation. We apply the overlap removal between leptons and jets of that analysis, the dilepton triggers of each year weighted by its integrated luminosity, and per-leg trigger efficiencies~\cite{ATLAS:2019dpa,ATLAS:2020gty}. Reconstruction, identification, vertex-association and isolation efficiencies are read as functions of $p_T$ from refs.~\cite{ATLAS:2019jvq,ATLAS:2020auj}. Since these isolation efficiencies are measured with isolated leptons from $Z$ decays, we multiply them by a test of the isolation cones of ref.~\cite{ATLAS:2024mrr}, from which the region takes its lepton definitions, against the other leptons of the event, without a correction for close-by leptons. The probability for an event to pass is summed exactly over all subsets of identified leptons.

At 25~GeV the signal uncertainty of 17.8\% consists of the isolation modeling (11\%, half the difference to a pure cone emulation), a 10\% allowance for the detector emulation, the lepton efficiencies (6.5\%), the cross section (5.7\%), the trigger (3\%), the simulation statistics (1.3\%) and the luminosity (0.8\%). Diagnostic variants of the emulation show how strongly the isolation of close-by leptons matters. A pure cone emulation lowers the ggF $A\varepsilon$ by 19--28\%. Removing the selected leptons from the isolation cones would raise it by 19--23\% at 12--40~GeV and by 80\% at 8~GeV, and dropping the isolation altogether would raise it by 45--50\% at 12--40~GeV and by a factor of 2.2 at 8~GeV. Fully efficient trigger legs would raise it by 9--11\%.

\paragraph{ATLAS \texorpdfstring{$\ge4\ell$}{4l} search, region SR5L.} The region of ref.~\cite{ATLAS:2021yyr} requires five leptons after the removal of low-mass pairs and of close pairs, in which both leptons of a pair closer than $\Delta R=0.6$ are removed if one of them has $p_T<30$~GeV. It removes the nearby signal leptons from the isolation cones. We apply its selection with the same efficiency treatment as above. Our statistical treatment reproduces the model-independent limit of the region within 3\% (18.4 compared with 17.9 events). The signal uncertainty is 15--16\% above 8~GeV and 43\% at 8~GeV, where the close-by correction of the isolation dominates.

\paragraph{CMS four-lepton category without OSSF pair.} For the category of ref.~\cite{CMS:2022nty}, fundamental bin 118 of the HEPData record~\cite{CMS:2022nty_hepdata}, we apply the lepton requirements of the search. Electrons and muons must have $p_T>10$~GeV within $|\eta|<2.5$ and 2.4, respectively, and a three-dimensional impact-parameter significance below 10, and electrons within $\Delta R<0.05$ of a muon are removed. We use the four leading leptons. The lepton efficiencies are the published maps in $p_T$, $|\eta|$ and the distance to the nearest lepton~\cite{CMS:2022nty_hepdata}. The single-lepton trigger thresholds of each year are weighted by the integrated luminosity, with unit trigger efficiency, and events with any lepton pair below 12~GeV or closer than $\Delta R=0.2$ are vetoed. The category observed one event over $1.87\pm1.41$ expected after the fit to the control regions ($3.86\pm1.52$ before it), and we assign a 20\% signal uncertainty.

\bibliographystyle{JHEP}
\bibliography{reference}

\end{document}